\pdfoutput=1
\documentclass[conference]{IEEEtran}
\IEEEoverridecommandlockouts

\usepackage{cite}
\usepackage{amsmath,amssymb,amsfonts}
\usepackage{algorithmic}
\usepackage{graphicx}
\usepackage{textcomp}
\usepackage{xcolor}
\usepackage{tikz}
\usepackage{eso-pic}

\usepackage{notation}
\newcommand{\rd}{\textcolor{black}}
\newcommand{\bl}{\textcolor{black}}

\newcommand{\be}{\begin{equation}}
\newcommand{\ee}{\end{equation}}
\newcommand{\ist}{\hspace*{.3mm}}
\newcommand{\rmv}{\hspace*{-.3mm}}

\newcommand{\nn}{\nonumber}
\newcommand{\trans}{^{\mathrm{T}}}
\def\BibTeX{{\rm B\kern-.05em{\sc i\kern-.025em b}\kern-.08em
    T\kern-.1667em\lower.7ex\hbox{E}\kern-.125emX}}
\begin{document}

\AddToShipoutPictureBG*{
  \AtPageLowerLeft{
    \put(\LenToUnit{\dimexpr(\paperwidth-\textwidth)/2\relax},\LenToUnit{0.4in}){
      \parbox[b]{\textwidth}{\footnotesize\centering \textcopyright\,2026 IEEE. Personal use of this material is permitted. Permission from IEEE must be obtained for all other uses, in any current or future media, including reprinting/republishing this material for advertising or promotional purposes, creating new collective works, for resale or redistribution to servers or lists, or reuse of any copyrighted component of this work in other works.}
    }
  }
}

\title{\huge Passive Acoustic Tracking of Multiple Sperm Whales in 3-D Using Belief Propagation With Integrated Ray-Tracing}
\author{\small
	\IEEEauthorblockN{
		Luisa Watkins\IEEEauthorrefmark{1}, 
		Pina Gruden\IEEEauthorrefmark{2},
		Erik Leitinger\IEEEauthorrefmark{3},
		Eva-Marie Nosal\IEEEauthorrefmark{4},
		and Florian Meyer\IEEEauthorrefmark{1}\\[1.5mm]
		\IEEEauthorblockA{
        \IEEEauthorrefmark{1} University of California San Diego, USA, 
        \IEEEauthorrefmark{2} Pina Gruden s.p., Slovenia,
        \IEEEauthorrefmark{3} Graz University of Technology, Austria,\\ and
        \IEEEauthorrefmark{4} University of Hawaii, USA
        \\[1mm]
	}}
    \small \texttt{\{l1watkins, flmeyer\}@ucsd.edu}; \texttt{\bl{erik.leitinger}@tugraz.at}; \texttt{\{pgruden, nosal\}@hawaii.edu}
    \vspace*{-4mm}
}

\maketitle

\begin{abstract}
\textit{Passive acoustic monitoring (PAM)} is a powerful technique for studying the distribution and behavior of marine mammals. While wide-baseline hydrophone arrays can accurately track sources over large areas, they present unique signal processing challenges due to the complex \bl{spatially and temporally varying} underwater propagation environment with multiple propagation paths, especially with multiple marine mammals present. In this paper, we develop a sequential Bayesian estimation approach to address these challenges. We integrate the computation of multipath arrivals based on ray-tracing into a nonlinear statistical model for multisensor multisource tracking based on \textit{time-difference-of-arrival (TDOA)} measurements. The new statistical model is used to develop a \textit{belief propagation (BP)} method implemented using particles. Our approach incorporates the TDOAs of direct and surface-reflected paths received by \bl{both individual bottom-mounted hydrophones and pairs of such hydrophones}. Parallel instances of probabilistic data association are performed for each individual hydrophone and hydrophone pair to associate TDOA measurements, provided by a \bl{preprocessing} stage, with the modeled TDOAs. The performance of our method is evaluated using two sets of real acoustic sperm whale data, comprising a single whale scenario and a multiple whale scenario. Analysis is supplemented with simulated data of multiple vocalizing sperm whales.
\end{abstract}


\section{Introduction}

\bl{\textit{Passive acoustic monitoring (PAM)}} serves as a critical tool for studying marine mammal populations, particularly endangered species, for which traditional visual surveys may be insufficient or impractical \cite{VanParijs2009, Bradford2014}. While single-sensor recordings can provide basic presence/absence information \cite{ladegaard2021soundscape,poyhonen2024high}, a more comprehensive understanding requires spatial localization, which necessitates \bl{multisensor} integration. A key challenge in tracking multiple whales using an array of hydrophones is measurement-origin uncertainty, i.e., it is unknown which measurement was generated by which whale \cite{BarWilTia:B11}. 
Typically, following preprocessing steps such as signal detection, classification or call separation, and association of arrivals across sensors, \bl{\textit{time-difference-of-arrival (TDOA)}} measurements are extracted from pairs of hydrophones for subsequent localization or tracking \cite{watkins71,Car:J81,MorWarDim:J06, White2006, Nosal2006, Helble2015,MeyTes:R16, Jang2023}.

In \cite{Jang2023}, a general signal-processing and object-tracking framework for tracking multiple whales in 3-D is introduced. The signal-processing stage aims to filter out instrument noise, compute TDOA measurements, and cluster measurements so that they satisfy the assumptions of the two subsequent Bayesian multiobject tracking stages \cite{MeyKroWilLauHlaBraWin:J18}. This work does not account for multipath propagation or changes in sound speed with depth since tracking is performed over a reasonably short range. 

Wide-baseline arrays, characterized by hydrophone separations on the order of kilometers, offer extensive spatial coverage for marine mammal monitoring but introduce additional challenges for signal preprocessing compared with compact array configurations. In particular, the received signal from the same whale can have significantly different waveforms at different receivers because the underwater propagation channel varies with location. On the other hand, \bl{multipath propagation} can potentially be exploited to improve localization accuracy \bl{\cite{LeiMeyMeiWitHla:C16,Wat2025,MeyGem:J21}}. Exploiting multipath propagation for localization typically requires the availability of a sound speed profile that characterizes changes in sound speed with depth.

Various approaches have been developed to spatially track and localize marine mammals with wide-baseline arrays. Some approaches aim to remove reflected arrivals \cite{White2006, Baggenstoss2011a, Jang2023}, whereas others leverage multipath propagation to improve localization accuracy \cite{Nosal2006, Nosal2007, Gruden2024}. For wide-baseline configurations, model-based approaches \cite{Gruden2024,Tiemann2004, Nosal2013} that account for range- and depth-dependent acoustic propagation through the water column provide substantially more accurate location estimates than methods that assume a constant sound speed. In \cite{Gruden2025}, a signal-processing method and a sequential Bayesian estimation method tailored to the tracking of marine mammals using wide-baseline arrays were introduced. To extract TDOA measurements across spatially distant receivers and in the presence of multiple whales with large \bl{\textit{signal-to-noise ratio (SNR)}} differences, binary maps are derived from the received signals, correlated, and used to extract and track TDOAs as they evolve over time. In the second stage, the extracted TDOAs are first tracked in the TDOA \bl{domain} and used to compute ambiguity surfaces that fuse TDOA measurements. From the ambiguity surfaces, 2-D/3-D measurements are extracted, and animals are spatially tracked through time. In both tracking stages, a linear measurement model is assumed, and a \bl{\textit{probability hypothesis density (PHD)}-type} tracking filter \cite{Gruden2021} is used to track in both TDOA and Cartesian space. Since surface reflections are intermittent, the second stage of this framework processes two types of ambiguity surfaces separately, and a minimum-hydrophone criterion is imposed on the processing chain. While this two-stage approach is effective, there is potential for information loss when ambiguity surfaces are computed under imposed minimum-hydrophone criteria, especially for surfaces based on the TDOAs of two surface reflections, since these arrivals are not frequent and may be collected by only a very small number of receivers. A version of this approach for tracking a single marine mammal is presented in \cite{Gruden2024}.

The method presented in this paper builds on \cite{Jang2023,Gruden2025} and allows surface-reflected information to be handled adaptively, thus utilizing all available information. \rd{Unlike \cite{Gruden2025}, there is no minimum-hydrophone criterion in the proposed method\bl{; instead,} all detected surface reflections are used, even if only recorded by one hydrophone.} Rather than computing intermediate ambiguity surfaces in the second stage, we employ a probabilistic framework based on \textit{factor graphs} and \bl{\textit{belief propagation (BP)}} to leverage multipath propagation, thereby directly handling the inherently nonlinear measurement model that relates TDOAs to animal positions \cite{KscFreLoe:01,IhlFisMosWil:05,MeyBraWilHla:J17}. Our method jointly processes TDOAs of both direct and surface-reflected paths received at single hydrophones or hydrophone pairs. In contrast to \cite{Jang2023}, the likelihood function within the factor graph integrates the acoustic ray-tracing engine \emph{Bellhop}, which accounts for \bl{sound speed} profiles to model multipath arrival times \cite{Por:I20}. The proposed method inherently addresses \bl{data association} ambiguities and measurement uncertainties, efficiently fusing information across multiple hydrophones and hydrophone pairs to probabilistically estimate multiple marine mammal trajectories.

We evaluate the performance of the proposed method on two sets of field data collected from a single sperm whale and multiple sperm whales, as well as simulated data from multiple sperm whales.

\section{Statistical Formulation}
\label{sec:statform}

Our aim is to estimate the time-varying joint whale state of $W$ sperm whales based on TDOA measurements resulting from multipath propagation. The sperm whales are indexed by $w \in \{1,\dots, W\}$\rd{, where $W$ is assumed fixed and known.}
The state of the $w$th whale at time step $n$ is $\V{x}_{n,w} = [\V{p}^\mathrm{T}_{n,w} \ist\ist \V{v}^{\mathrm{T}}_{n,w}]\trans$, where $\V{p}_{n,w} = [p_{n,w}^{(1)}\ist\ist p_{n,w}^{(2)}\ist\ist p_{n,w}^{(3)}]\trans$ and $\V{v}_{n,w} = [v_{n,w}^{(1)}\ist\ist v_{n,w}^{(2)}\ist\ist v_{n,w}^{(3)}]\trans$ are the position and velocity, respectively, defined for a 3-D \bl{$(x,y,z)$} coordinate system. \bl{This state} evolves over time $n$ according to a prescribed state transition \textit{probability density function (PDF)} $f( \V{x}_{n,w} | \V{x}_{n-1,w})$ \cite{BarWilTia:B11}. \rd{Due to this state transition, each whale's index is preserved over time, thus avoiding the challenge of maintaining labels for an unknown number of objects \cite{vo2013labeled,kropfreiter2022efficient,garcia2019multiple}.}
At \bl{$n=0$}, the prior $f(\V{x}_{0,w})$ is assumed known for each whale $w \in \{1,\dots\mathpunct{\bl{,}} W\}$. The joint whale state is denoted as $\V{x}_{n} \triangleq \big[\V{x}_{n,1}^\mathrm{T} \ist\ist \V{x}_{n,2}^{\mathrm{T}} \ist \cdots \ist \V{x}_{n,W}^{\mathrm{T}} \big]\trans$\rmv\rmv. It is assumed that whales evolve in time independently of each other, i.e., $f( \V{x}_n | \V{x}_{n-1}) = \prod^{W}_{w=1} \ist f( \V{x}_{n,w} | \V{x}_{n-1,w})$ and that whale states are a priori independent at \bl{$n = 0$}, i.e., $f( \V{x}_0) = \prod^{W}_{w=1} \ist f( \V{x}_{0,w})$. 

The vocalizations or clicks of the sperm whales are received by $H$ spatially distributed synchronized hydrophones\rd{, whose positions are assumed known.} Every individual hydrophone and every pair of hydrophones can be considered a sensor that generates TDOA measurements of clicks, i.e., we have $S \rmv\rmv=\rmv\rmv H \rmv\rmv+\rmv\rmv \bl{\binom{H}{2}}$ sensors. The \rd{$S_{\mathrm{I}} = H$} sensors that consist of a single hydrophone are considered to be \textit{Type I} sensors, whereas the $\bl{\binom{H}{2}}$ sensors that consist of a pair of hydrophones are considered to be \textit{Type II} sensors. The $S$ sensors are indexed as $s \in \{1,\dots,S_{\mathrm{I}},S_{\mathrm{I}}+1,\dots,S\}$, with $S_{\mathrm{I}}$ sensors of Type I indexed first, followed by $S - S_{\mathrm{I}}$ sensors of Type II.

Two propagation paths are considered for the acoustic propagation environment, the \textit{direct path (DP)} and the \rd{\textit{surface reflection (SR)}}, reflected by the water surface. \rd{Pairs of these paths relate to the TDOA measurements and are indexed by $p$.} A Type I sensor can produce at most one TDOA measurement generated from the clicks of each sperm whale. This TDOA measurement is related to the pair of paths DP-SR ($p=0$). Alternatively, a Type II sensor can produce up to $P\rmv=\rmv4$ TDOA measurements generated by each sperm whale. These four measurements are related to the pairs of paths DP$1$-DP$2$ ($p\rmv=\rmv1$), DP$1$-SR$2$ ($p\rmv=\rmv2$), SR$1$-DP$2$ ($p\rmv=\rmv3$), and SR$1$-SR$2$ ($p\rmv=\rmv4$). Therefore, the maximum number of measurements generated by each sperm whale for a Type I sensor is $P\rmv=\rmv1$, whereas for a Type II sensor, $P\rmv=\rmv4$. The maximum number of total measurements generated by all sperm whales for either sensor type is $L = PW$.

Let $\V{y}_{1:n}$ be all TDOA measurements received up to and including time step $n$ across all sensors. Using these measurements, the joint whale state $\V{x}_n$ is estimated by the \textit{minimum mean-squared-error (MMSE)} estimator \cite{Kay:B93}, i.e.,
\vspace{-1mm}
\begin{align}
\label{eq:mmse}
\hat{\V{x}}^\text{MMSE}_{n} \,\triangleq\rmv \int\rmv \V{x}_n \ist f(\V{x}_n |\V{y}_{1:n}) \ist \mathrm{d}\V{x}_n.\\[-7mm]\nn
\end{align}
The posterior PDF $f(\V{x}_n |\V{y}_{1:n})$, which describes the probability of the joint whale state given the measurements, is required for this estimator and can be calculated sequentially \cite{Wat2025,MeyGem:J21}\vspace{0mm}.

\subsection{Measurement Model}

At each time step $n$, TDOA measurements are received across the $S$ sensors \rd{and are provided by the first stage of the framework in \cite{Gruden2024,Gruden2025}, which extracts TDOAs from cross-correlograms. The generation of TDOAs by pairs of paths can be modeled statistically.} We define this measurement vector as $\V{y}_n = \big[\V{y}^{(1)\bl{\mathrm{T}}}_{n} \dots \V{y}^{(S)\bl{\mathrm{T}}}_{n} \big]\trans$, where $\V{y}^{(s)}_{n} \triangleq \big[y_{n,1}^{(s)}  \cdots  y^{(s)}_{n,M_n^{(s)}} \big]\trans$ is the TDOA measurement vector for sensor $s \in \{1,\dots,S\}$. Each sensor's measurement vector $\V{y}^{(s)}_{n}$ is of length $M^{(s)}_{n}$, defining the number of detected TDOAs for sensor $s$ at time step $n$. Each received measurement $y_{n,m}^{(s)}, m \in \{1,\dots,M^{(s)}_n\}$ can be statistically modeled, depending on the sensor type.

For a Type I sensor $s \in \{1,\dots,S_{\mathrm{I}}\}$, there are $L\rmv=\rmv\rmv W$ possible pairs of paths that could potentially generate a measurement. For each sperm whale $w \in \{1, \dots, W\}$, there is only one possible pair of paths, namely DP-SR, that could generate a measurement, i.e.\bl{,} at most one entry of $\V{y}^{(s)}_{n}$ has been generated by each sperm whale. The measurement $y_{n,m}^{(s)}, m \in \{1,\dots,M^{(s)}_n\}$ generated by the pair of paths DP-SR of the $w$th whale, indexed by $p\rmv\rmv=\rmv\rmv0$, is modeled as
\rd{\vspace{-1mm} 
\begin{align}
	\label{eq:messmodel}
	y_{n,m}^{(s)} = h^{(s)}_p(\V{x}_{n,w}) + \epsilon_{n,w,p}^{(s)},\\[-6mm]\nn
\end{align}
where $\epsilon_{n,w,p}^{(s)}$ is zero-mean Gaussian noise with variance $(\sigma^{(s)})^2$.}
For a Type I sensor, only $p=0$ is valid. The nonlinear function $h^{(s)}_p(\cdot)$ provides the modeled TDOA value related to sensor $s$ and the pair of paths DP-SR originating from the input $w$th whale state $\V{x}_{n,w}$. This nonlinear function is based on the underwater acoustic ray-tracing engine Bellhop that accounts for sound speed profiles to model multipath arrival times \cite{Por:I20}. In particular, Bellhop is used to calculate the \textit{time-of-arrival (TOA)} for each of the paths in the pair DP-SR that travels from the $w$th whale state $\V{x}_{n,w}$ to the hydrophone of sensor $s \in \{1,\dots,S_{\mathrm{I}}\}$. The difference of the TOAs of the two paths gives the modeled TDOA value for $h^{(s)}_p(\V{x}_{n,w})$.
\rd{Measurement noise, denoted as $\epsilon_{n,w,p}^{(s)}$, is mostly governed by errors in extracting the TDOAs, which can be assumed independent across \bl{time step $n$, sensor $s$, whale $w$, and pair of paths $p$}.
Assuming measurement noise is statistically independent is key for developing the probabilistic framework used in the proposed method. The measurement noise variance, denoted as $(\sigma^{(s)})^2$, is assumed constant across \bl{time step} $n$, whale $w$, and pair of paths $p$ for simplicity.}

For a Type II sensor $s \in \{S_{\mathrm{I}}+1,\dots,S\}$, there are $L\rmv=\rmv4W$ possible pairs of paths that can potentially generate a measurement. For each sperm whale $w \in \{1, \dots, W\}$, there are $P\rmv=\rmv4$ possible pairs of paths that could generate a measurement. This indicates that at most one entry of $\V{y}^{(s)}_{n}$ is associated with each pair of paths of the $w$th whale and at most four entries are associated with this whale. The measurement $y_{n,m}^{(s)}$ generated by the pair of paths $p$ of the $w$th whale is modeled as in \eqref{eq:messmodel}, where all $p \in \{1,2,3,4\}$ are valid for a Type II sensor. The nonlinear function $h^{(s)}_p(\cdot)$ uses Bellhop to calculate the TOAs for each of the paths in pair $p$ that travels from the $w$th whale state $\V{x}_{n,w}$ to the corresponding hydrophones of the pair associated with sensor $s \in \{S_{\mathrm{I}}+1,\dots,S\}$. Once again, the difference in the TOAs provides the modeled TDOA value. \rd{The measurement noise $\epsilon_{n,w,p}^{(s)}$ can again be assumed independent across \bl{time step $n$, sensor $s$, whale $w$, and pair of paths $p$}. The same constant assumption for $(\sigma^{(s)})^2$ holds for Type II sensors.}

The measurement model in \eqref{eq:messmodel} directly provides the likelihood function describing the probability distribution of the TDOA measurement $y_{n,m}^{(s)}$ given the state $\V{x}_{n,w}$ and the assumed $p$th pair of paths of the $w$th whale. When $\V{x}_{n,w}$ is given, $h^{(s)}_p(\V{x}_{n,w})$ is fixed and the conditional PDF $\vspace{-0.5mm}f_p^{(s)}( y_{n,m}^{(s)} \ist\big|\ist \V{x}_{n,w})$ follows a Gaussian distribution with mean $h^{(s)}_p(\V{x}_{n,w})$ and variance $(\sigma^{(s)})^2$\vspace{-.5mm}.

\subsection{Measurement Uncertainties and Association Vectors}
\label{sec:measUncertain}

The measurement model in \eqref{eq:messmodel}, and thus the resulting likelihood function $\vspace{-0.5mm}f_p^{(s)}( y_{n,m}^{(s)} \ist\big|\ist \V{x}_{n,w})$, requires knowledge of the origin of $y_{n,m}^{(s)}$, i.e., which $p$th pair of paths of which $w$th whale generates the $m$th measurement of sensor $s$. Due to the presence of multiple sperm whales and the resulting multiple pairs of paths, this association between pair of paths and measurement is unknown. Additionally, TDOA measurement extraction is subject to errors. There are \textit{false positives}, i.e., measurements that have not been generated by a click, and \textit{false negatives}, i.e., certain pairs of paths related to a click do not generate any TDOA measurements. Thus, measurements are subject to measurement-origin uncertainty \cite{BarWilTia:B11}.

For a sensor $s \in \{1,\dots,S\}$, the distribution of false positive TDOA measurements $f_{\text{FP}}^{(s)}\big( y^{(s)}_{n,m} \big)$ is modeled as uniform on an interval defined by the sensor's specific maximum absolute TDOA $y^{(s)}_{\text{max}}$. For a Type I sensor $s \in \{1,\dots,S_{\mathrm{I}}\}$, the false positives are defined on $[0,y^{(s)}_{\text{max}}]$; there are only positive measurement values since the DP always arrives before the SR, giving a positive-valued TDOA. For a Type II sensor $s \in \{S_{\mathrm{I}}+1,\dots,S\}$, the false positives are defined on $[-y^{(s)}_{\text{max}},y^{(s)}_{\text{max}}]$; negative values are included since the combination of two DPs or two SRs may result in a negative-valued TDOA.
The number of false positive measurements is distributed according to a Poisson distribution with mean $\mu_{\mathrm{FP}}$. A false negative is defined as a failure in generating a TDOA measurement for a pair of paths of a sperm whale, which is described by an independent Bernoulli trial with detection probabilities $d_p^{(s)}(\V{x}_{n,w}) \in [0,1], p \in \{0,\dots,4\}$. Only $p=0$ is valid for a Type I sensor ($s \in \{1,\dots ,S_{\mathrm{I}} \}$), indicating the pair of paths DP-SR for each whale, whereas all $p \in \{1,2,3,4\}$ are valid for a Type II sensor ($s \in \{S_{\mathrm{I}}+1,\dots,S \}$), indicating the four possible pairs for each whale. All parameters $\mu_{\mathrm{FP}}$ and $d_p^{(s)}(\cdot), p \in \{0,\dots,4\}$ can either be set to a constant value or learned during runtime.

Possible associations of TDOA measurements can be modeled statistically by introducing \textit{data association variables and vectors} for Type I and Type II sensors.
To perform accurate state estimation, two key assumptions for the possible associations between TDOA measurements and pairs of paths are used; at \bl{time step} $n$ and sensor $s$, (i) a pair of paths generates at most one measurement and (ii) \bl{a measurement originates from at most one pair of paths} \cite{BarWilTia:B11}.

For a sensor $s \in \{1,\dots,S\}$, the \textit{paths-oriented} data association variable $a^{(s)}_{n,\ell}, \ell \in \{1,\dots,L\}$ indicates if the $\ell$th pair of paths generates a measurement. For a Type I sensor $s \in \{1,\dots,S_{\mathrm{I}}\}$, only one pair of paths of each sperm whale can generate a measurement, indicating $L\rmv=\rmv W$. Therefore, for a Type I sensor, \bl{$\ell = w$ and} $a^{(s)}_{n,\ell}$ indicates if the pair of paths DP-SR of whale $w \in \{1, \dots, W\}$ generates a measurement, i.e., $a^{(s)}_{n,\ell} = m \in \{1,\dots,M^{(s)}_{n}\}$ if the pair DP-SR of whale $w$ generates a TDOA measurement or $a^{(s)}_{n,\ell} = 0$ if the pair DP-SR of whale $w$ does not generate a measurement, which is a false negative. For a Type II sensor $s \in \{S_{\mathrm{I}}+1,\dots,S\}$, each sperm whale has four pairs of paths that can generate a measurement, indicating $L\rmv=\rmv 4W$. Without loss of generality, we assume that the four pairs of paths corresponding to each whale $w \rmv\in\rmv \{1,\dots,W\}$ are indexed by $\ell = 4(w\rmv-\rmv1)\rmv+\rmv p$,  $p \rmv\in\rmv \{1,2,3,4\}$, respectively. This implies that for Type II sensors, $a^{(s)}_{n,\ell}$ represents the association between a measurement and the pair of paths with index $p = \bmod(\ell - 1, 4) + 1 $ of the whale with index $w = (\ell-p)/4 \rmv + \rmv 1$. For a sensor $s \in \{1,\dots,S\}$, association variables are organized in an association vector, i.e., $\V{a}^{(s)}_{n} \triangleq \big[a^{(s)}_{n,1} \ist\ist a^{(s)}_{n,2} \ist \cdots \ist a^{(s)}_{n,L} \big]\trans$, where $L\rmv=\rmv W$ for Type I sensors and $L\rmv=\rmv 4W$ for Type II sensors. For future reference, we introduce the following factor, which summarizes the measurement model related to \bl{the association of the pair of paths} $\ell$ at sensor $s$ \cite{MeyKroWilLauHlaBraWin:J18}, \vspace{-.5mm} i.e.,
\begin{equation}
\vcenter{\hbox{$
\begin{aligned}
&r_{\ell}^{(s)}\big( \V{x}_{n,w} , a^{(s)}_{n,\ell}, M_n^{(s)}; \V{y}^{(s)}_n\big) \nn \\
& \hspace{1mm} \triangleq \begin{cases}
    \displaystyle\frac{d_p^{(s)}\big(\V{x}_{n,w}\big)f_{\ell}^{(s)}\Big( y_{n,a^{(s)}_{n,\ell}}^{(s)} \ist\big|\ist \V{x}_{n,w}, a^{(s)}_{n,\ell}\Big)}{\mu_{\mathrm{FP}}f_{\text{FP}}^{(s)}\bigg( y_{n,a^{(s)}_{n,\ell}}^{(s)}\bigg)} , 
  & a^{(s)}_{n,\ell} \!\neq 0 \nn\\[2mm]
     1 \!-\! d_p^{(s)}\big(\V{x}_{n,w}\big) , 
  & \text{otherwise.}
  \end{cases}
\end{aligned}
$}}
\end{equation}
\rd{When the $\ell$th pair of paths is assumed to generate a measurement ($a^{(s)}_{n,\ell} \!\neq 0$\bl{)}, this factor describes the ratio between the likelihood the measurement was generated from that pair of paths and the likelihood it is a false positive. When the $\ell$th pair of paths is assumed to not generate a measurement ($a^{(s)}_{n,\ell} = 0$), this factor is the probability of a false negative.}
Note that the likelihood function, introduced as $f_p^{(s)}( y_{n,m}^{(s)} \ist\big|\ist \V{x}_{n,w})$, is now expressed as $f_{\ell}^{(s)}\Big( y_{n,a^{(s)}_{n,\ell}}^{(s)} \ist\big|\ist \V{x}_{n,w}, a^{(s)}_{n,\ell}\Big)$, indicating that the association between the $m$th measurement and the $\ell$th pair of paths, which corresponds to the $p$th pair of paths of the $w$th whale, is known when $a^{(s)}_{n,\ell}$ is given.

For scalability and efficiency reasons \cite{MeyKroWilLauHlaBraWin:J18,WilLau:J14}, we also define the \textit{measurement-oriented} data association vector $\V{b}^{(s)}_n \mathrel{\bl{\triangleq}} [b_{n,1}^{(s)} \dots b_{n,M_n^{(s)}}^{(s)}]^{\bl{\mathrm{T}}}$ which indicates the origin of a measurement with index $m \in \{1,\dots,M_n^{(s)}\}$, i.e.\bl{,} $b^{(s)}_{n,m} = \ell$ if the $m$th measurement is generated by the pair of paths $\ell \in \{1,\dots,L\}$ or $b^{(s)}_{n,m} = 0$ if the measurement is a false positive\vspace{1mm}. 

\section{PDF Formulations for Estimation Method}

\begin{figure}[t]
    \vspace{-2mm}
    \centering
    \includegraphics[width=\columnwidth]{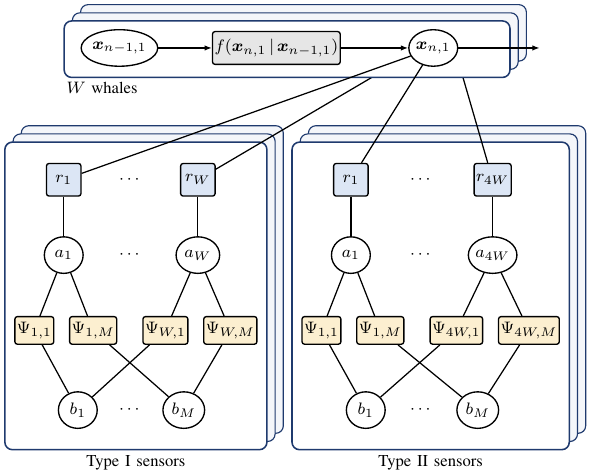}
    \vspace{-5mm}
    \caption{\rd{Factor graph representing the factorization of the joint posterior in \eqref{eq:jointposterior}. One time step $n$ is shown for the scenario of $W$ whales with $S_{\mathrm{I}}$ sensors of Type I and $S-S_{\mathrm{I}}$ sensors of Type II. For legibility, the following short notations are used: $r_{\ell} \triangleq r_{\ell}^{(s)}\big( \V{x}_{n,w} , a^{(s)}_{n,\ell}, M_n^{(s)}; \V{y}^{(s)}_n\big)$, $\Psi_{\ell,m} \triangleq \Psi_{\ell\bl{,}m}(a_{n,\ell}^{(s)},b_{n,m}^{(s)})$, $M \triangleq M_n^{(s)}$, $a_{\ell} \triangleq a^{(s)}_{n,\ell}$, and $b_m \triangleq b_{n,m}^{(s)}$.}}
    \label{fig:factorgraph}
    \vspace{-7mm}
\end{figure}

To accurately estimate the time-varying \bl{joint state of the sperm whales}, the \textit{marginal posterior PDF} $f(\V{x}_n |\V{y}_{1:n})$ is needed, as shown in \eqref{eq:mmse}. To compute this, we first calculate the \textit{joint posterior PDF} of all random variables up to \bl{time step} $n$, based on the statistical model developed above. For all measurements $\V{y}_{1:n}$ observed and thus fixed and based on common assumptions \cite{Wat2025,MeyGem:J21,MeyKroWilLauHlaBraWin:J18}, we\vspace{-.5mm} obtain
\vspace{-2mm}
\begin{align}
f( \V{x}_{\bl{0}:n}, \V{a}_{1:n}, \V{b}_{1:n} |  \V{y}_{1:n}) &\propto  f( \V{x}_0) \prod^{n}_{n'=1} f( \V{x}_{n'} | \V{x}_{n'-1})   \nonumber  \\[-1mm]
&\hspace{0mm}\times \prod^{S}_{s=1} R^{(s)}\big( \V{x}_{n'} , \V{a}_{n'}^{(s)}, M_{n'}^{(s)}; \V{y}^{(s)}_{n'}\big) \nonumber \\[-1mm]
&\hspace{0mm}\times \prod_{\ell=1}^L \prod_{m=1}^{M_{n'}^{(s)}} \Psi_{\ell\bl{,}m}(a_{n',\ell}^{(s)},b_{n',m}^{(s)}),
\label{eq:jointposterior}\\[-6mm]\nn
\end{align}
where $\propto$ indicates equality up to a constant.
Here, for the sake of compactness, we introduced the\vspace{-.7mm} notation
\begin{align}
&R^{(s)}\big( \V{x}_n , \V{a}_n^{(s)}, M_n^{(s)}; \V{y}^{(s)}_n\big) \nn\\
&\hspace{25mm}= \prod_{\ell=1}^L r_{\ell}^{(s)}\big( \V{x}_{n,w} , a^{(s)}_{n,\ell}, M_n^{(s)}; \V{y}^{(s)}_n\big),\nn \\[-7mm]\nn
\end{align}
where $L\rmv=\rmv W$ for Type I sensors and $L\rmv=\rmv 4W$ for Type II sensors.
\bl{The indices $w$ and $p$ are} calculated from $\ell$ as stated in Section \ref{sec:measUncertain}.
The factor $R^{(s)}\big( \V{x}_n , \V{a}_n^{(s)}, \allowbreak M_n^{(s)}; \V{y}^{(s)}_n\big)$ describes the statistical model of how TDOA measurements are generated in the presence of measurement-origin uncertainty, incorporating terms introduced in Section \ref{sec:statform}. The factor $\Psi_{\ell\bl{,}m}(a_{n,\ell}^{(s)},b_{n,m}^{(s)})$ enforces the association assumptions, checking the validity of the association vectors $\V{a}_n^{(s)}$ and $\V{b}_n^{(s)}$\rd{, as defined in \cite{Wat2025}. The factorization in \eqref{eq:jointposterior} is represented by the factor graph depicted in Fig. \ref{fig:factorgraph}.}

In order to efficiently compute approximations of the marginal posterior $f(\V{x}_n |\V{y}_{1:n})$ from the joint posterior in \eqref{eq:jointposterior}, we use the factor graph representation to develop BP, which follows the rules of the \textit{sum-product algorithm (SPA)} \cite{LeiMeyMeiWitHla:C16,KscFreLoe:01,IhlFisMosWil:05,MeyBraWilHla:J17}. To implement the SPA rules for the factor graph, we use \bl{a particle-based implementation, i.e., a} \textit{particle filter} \cite{AruMasGorCla:02}. \rd{The resulting BP algorithm and particle filter implementation follow \cite{Wat2025,MeyBraWilHla:J17}, but for TDOAs of Type I and Type II sensors; details are not included here to avoid redundancy. Probabilistic data association is performed by BP for all sensors over all possible associations of measurements and pairs of paths, modeled by $\V{a}_n^{(s)}$ and $\V{b}_n^{(s)}$ as discussed in Section \ref{sec:measUncertain}.}
Bellhop is used to \bl{precompute} a grid of modeled TOAs for both the DP and SR. 
\rd{This is achieved by modeling the DP and SR arrivals to each hydrophone, originating from points on a 2-D grid spanning \bl{[0,10\,km]} in range and \bl{[0,1800\,m]} in depth, with a resolution of \bl{50\,m} in range and \bl{10\,m} in depth. The TOAs are computed by using a given depth-dependent sound speed profile for all modeled arrivals.} Within the particle filter, fast interpolation is done on this grid to extract modeled TDOAs for each particle, which \bl{are} then used as input to the likelihood function.
This implementation leads to $W$ sets of $J$ particles with their corresponding weights $\big\{(\V{x}_{n,w}^{(j)},\omega_{n,w}^{(j)})\big\}_{j=1}^J$ that \bl{represent the marginal posteriors $f(\V{x}_{n,w} |\V{y}_{1:n})$}, $w \in \{1,\dots, W\}$ at each \bl{time step} $n$. Using these particles, \bl{the subvectors $\hat{\V{x}}^\text{MMSE}_{n,w}$ of the estimate in} \eqref{eq:mmse} are calculated as $\hat{\V{x}}^\text{MMSE}_{n,w} \ist=\ist \sum_{j=1}^{J} \omega_{n,w}^{(j)} \V{x}_{n,w}^{(j)}$.

\section{Performance Evaluation}
The proposed framework is demonstrated on sperm whale (\textit{Physeter macrocephalus}) data from the US Navy’s Atlantic Undersea Test and Evaluation Center (AUTEC) test range from the 2nd Detection Classification Localization and Density Estimation (DCLDE) workshop \cite{adam2006overview}. One dataset includes about 25 minutes of clicks emitted by a single sperm whale. A second dataset includes about 20 minutes of clicks emitted by multiple sperm whales, the number of which changes through the record. Since our method assumes that the number of sources is fixed and known, only \bl{about 6 minutes of the data are used}, during which $W = 3$ sperm whales vocalize consistently. For both datasets, the sampling rate was 48\,kHz and five bottom-mounted hydrophones were used, spaced \bl{approximately 3.7--7.6\,km} apart. With $H = 5$ hydrophones, $S = 15$ sensors are used to implement our method, with $S_{\mathrm{I}} = 5$ sensors of Type I and $S - S_{\mathrm{I}} = 10$ sensors of Type II. No ground truth tracks are known for the sperm whales in these datasets, but previous results are used as a comparison \cite{Gruden2024, Gruden2025, Nosal2007, Nosal2013}.

Due to the lack of surface reflections present in the multiple whale dataset, very few depth estimates of the multiple whales are provided by the previous methods, as the sparse measurements make it difficult to track in depth.
As such, our proposed method's performance is evaluated on simulated data of multiple vocalizing sperm whales. This simulated scenario's ground truth trajectories are the estimated tracks of \cite{Gruden2025}, with the sparsely estimated depth tracks linearly interpolated in time.
Measurement generation is simulated based on these ground truth tracks and the sensors of the original dataset.

The implementation setup is as follows. For the $w$th whale state $\V{x}_{n,w} = [\V{p}\trans_{n,w} \ist\ist \V{v}\trans_{n,w}]\trans, w \in \{1,\dots,W\}$, motion is modeled by a constant-velocity model \cite{ShaKirLi:B02}, i.e.,
\vspace{-1.8mm}
\begin{align}
\V{x}_{n,w} =  { \begin{pmatrix}
   \M{I}_3 & T_n\times\M{I}_3 \\
   \M{0}_3 & \M{I}_3
  \end{pmatrix} } \ist\M{x}_{n-1,w} + { \begin{pmatrix}
   \frac{T_n^2}{2}\times\M{I}_3 \\
   T_n\times\M{I}_3
  \end{pmatrix} } \V{u}_{n,w}\bl{,}
  \label{eq:stateTransition}\\[-7mm]\nn
\end{align}
where the scan time \bl{is} $T_n = 10$\bl{\,s}, the driving noise \bl{is} $\V{u}_{n,w} \sim \Set{N}(\V{0},\M{\Sigma}_u )$, \bl{and} $\M{I}_3$ and $\M{0}_3$ indicate the identity matrix and zero matrix of dimension 3, respectively.
For the single whale dataset, $\M{\Sigma}_u  \!= 0.01 \ist \text{m}^2/\text{s}^4\times\M{I}_3$. For the multiple whale dataset and simulated data,
$\M{\Sigma}_u = \begin{pmatrix}
    0.1 \ist \text{m}^2/\text{s}^4 \times\M{I}_2  & 0  \\
    0  & 0.005 \ist \text{m}^2/\text{s}^4
\end{pmatrix}$ and $\M{\Sigma}_u  \!= 0.1 \ist \text{m}^2/\text{s}^4\times\M{I}_3$, respectively, where $\M{I}_2$ indicates the identity matrix of dimension 2. The driving noise variance in depth is intentionally reduced for the \bl{multiple whale} dataset compared to the simulated data since few surface reflections, hence few measurements, are available. The three-dimensional Gaussian random vectors $\V{u}_{n,w}$ are independently and identically distributed across both time step $n$ and whale $w$.
 With \eqref{eq:stateTransition}, the $w$th state transition function is defined, and thus also the joint whale state transition function, as introduced in Section \ref{sec:statform}. The prior distribution \bl{is} $\bl{\V{x}_{0,w}} \sim \Set{N}(\bl{\V{\mu}}_{\V{x}_{0,w}},\M{\Sigma}_{\V{x}_0})$, where $\M{\Sigma}_{\V{x}_0} = \begin{pmatrix}
    (5 \ist \text{m})^2\times\M{I}_3 & \M{0}_3 \\
    \M{0}_3 & (0.5 \ist \text{m}/\text{s})^2\times\M{I}_3
\end{pmatrix}$.
For the single whale dataset, $\bl{\V{\mu}}_{\V{x}_{0,1}}$ is drawn from a Gaussian distribution with mean equal to the first time instance estimate in \cite{Gruden2024} and covariance equal to $\M{\Sigma}_{\V{x}_0}/2$. For the multiple whale dataset and simulated data, $\bl{\V{\mu}}_{\V{x}_{0,w}}, w \in \{1,2,3\}$ is drawn from a Gaussian distribution with mean equal to the first time instance estimate in \cite{Gruden2025} and covariance equal to $\M{\Sigma}_{\V{x}_0}/100$. Note that for the simulated data, this first time instance estimate is the ground truth. When implementing the particle filter for these three scenarios, $J = 10^4$ particles are used.

The TDOA measurement noise standard deviation $\sigma^{(s)}$, as defined in \eqref{eq:messmodel}, is estimated from the two datasets. For the single whale dataset, $\sigma^{(s)} = 0.001$\bl{\,s} for $s \in \{1,\dots,5\}$ and $\sigma^{(s)} = 0.025$\bl{\,s} for $s \in \{6,\dots,15\}$. For the multiple whale dataset, $\sigma^{(s)} = 0.005$\bl{\,s} for $s \in \{1,\dots,5\}$ and $\sigma^{(s)} = 0.006$\bl{\,s} for $s \in \{6,\dots,15\}$. The values of $\sigma^{(s)}$ used for the multiple whale dataset are also used for the simulated data.
The maximum absolute TDOA value $y^{(s)}_{\text{max}}$ is determined by \bl{the sensor geometry}, with $y^{(s)}_{\text{max}} = 2$\bl{\,s} chosen for $s \in \{1,\dots,5\}$ and $y^{(s)}_{\text{max}} = 8$\bl{\,s} for $s \in \{6,\dots,15\}$. Due to similar sensor geometries, these values are used for all three scenarios.
The mean \bl{number} of false positives for all sensors of all scenarios is defined as $\mu_{\mathrm{FP}} = 10$.
\rd{For the \bl{multiple whale dataset and the simulated data}, the minimum distance between any two whales is about \bl{1.2\,km} so that TDOAs of different whales differ by at least $3\sigma^{(s)}$ at nearly all Type II sensors. As such, these TDOAs are clearly distinguishable, and merged measurements, which would violate assumption (ii) in Section \ref{sec:measUncertain}, are not considered \cite{beard2015bayesian,saucan2023data}.}

\begin{figure}
    \centering
    \includegraphics[scale=0.45]{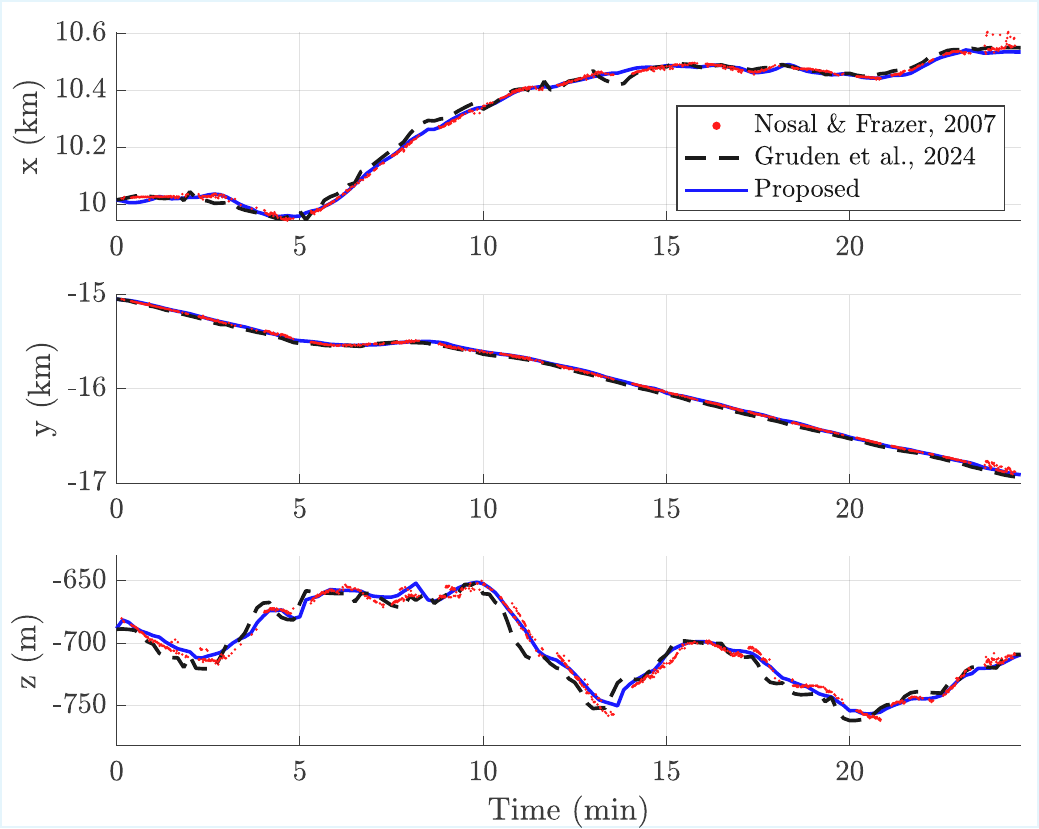}
    \vspace{-4mm}
    \caption{Comparison of the 3-D tracking results of our proposed method with the methods in \cite{Nosal2007,Gruden2024} for the single sperm whale dataset. Results of our proposed method are obtained by averaging over 100 Monte Carlo runs.}
    \label{fig:dataResultsSingle}
    \vspace{-3mm}
\end{figure}

Two propagation paths are considered for each whale $w \in \{1,\dots,W\}$ so that $P=1$ for Type I sensors and $P=4$ for Type II sensors. For all sensors $s \in \{1,\dots,15\}$ and all valid pairs of paths $p \in \{0,\dots,4\}$ of each whale, the probabilities of detection are independent of the $w$th whale state, i.e., $d_{p,w}^{(s)} = d_p^{(s)}(\V{x}_{n,w})$. 
All whales are equally likely to generate TDOA measurements via the propagation paths involved at each sensor $s$, i.e., $d_p^{(s)} = d_{p,w}^{(s)}, w \in \{1,\dots,W\}$.
Each $d_p^{(s)}$ is the product of the \bl{detection} probabilities of the two paths of pair $p$ involved at sensor $s$. For $s \in \{1,\dots,5\}$, if $\xi_{\mathrm{DP}}^{(s)}$ and $\xi_{\mathrm{SR}}^{(s)}$ indicate \bl{those} of the DP and SR paths, respectively, then this indicates that $d_0^{(s)} = \xi_{\mathrm{DP}}^{(s)}\times \xi_{\mathrm{SR}}^{(s)}$.
For sensor $s \in \{6,\dots,15\}$, this indicates that $d_p^{(s)} \in \{(\xi_{\mathrm{DP}}^{(s)})^2,\xi_{\mathrm{DP}}^{(s)}\times \xi_{\mathrm{SR}}^{(s)},(\xi_{\mathrm{SR}}^{(s)})^2\}, p \in \{1,2,3,4\}$. The \bl{detection} probabilities of the DP and SR paths are set to $\xi_{\mathrm{DP}}^{\bl{(s)}}=0.8$ and $\xi_{\mathrm{SR}}^{\bl{(s)}}=0.5$, respectively, for all $s \in \{1,\dots,15\}$ in all three scenarios, indicating that the values are independent of the sensor $s$.

Results of 3-D tracking for the single whale dataset are shown in Fig. \ref{fig:dataResultsSingle}, which compares our proposed method with those in \cite{Nosal2007,Gruden2024}. The results of our proposed method are based on averaging over 100 Monte Carlo runs. Our method successfully localizes and tracks the sperm whale, with very similar results to previous work, while not assuming any linearity in the model. Note that the method in \cite{Nosal2007} gives position estimates at each click (represented as dots), whereas the proposed method and that in \cite{Gruden2024} are Bayesian methods that track over time (\bl{represented as} lines). No ground truth track is known for the sperm whale in this dataset, but the results are consistent with previous results.

\begin{figure}
    \centering
    \includegraphics[scale=0.45]{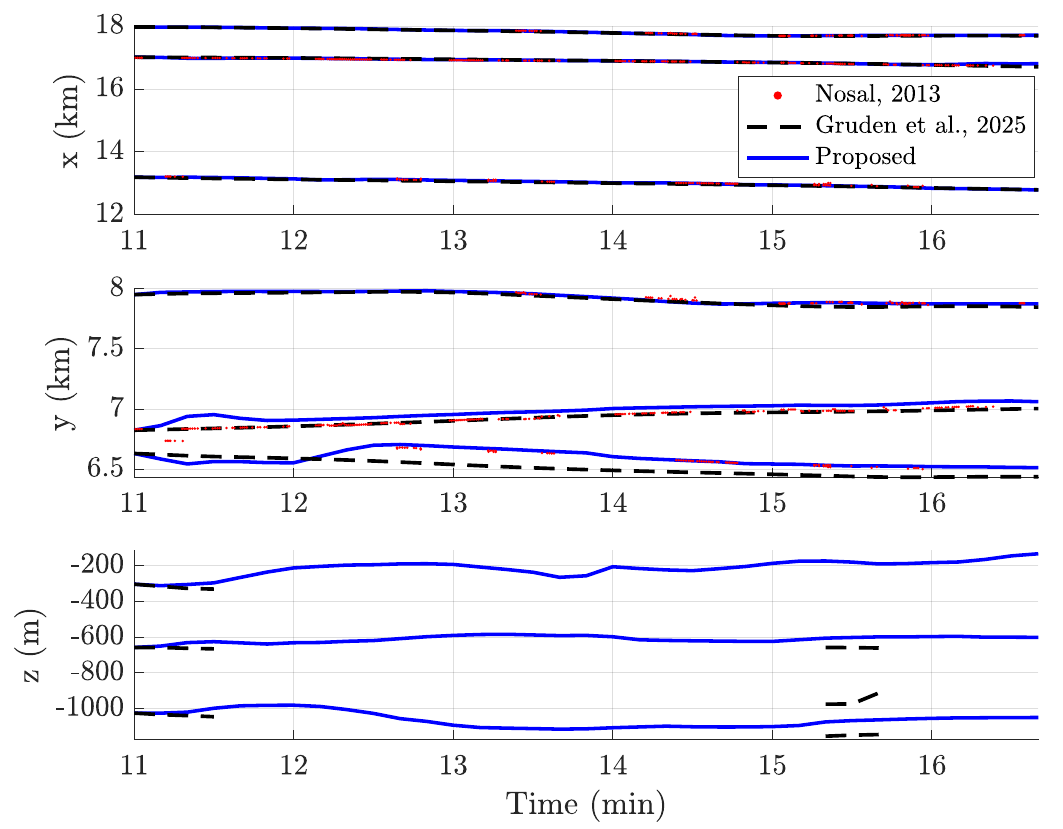}
    \vspace{-4mm}
    \caption{Comparison of the 3-D tracking results of our proposed method with the methods in \cite{Nosal2013,Gruden2025} for the dataset of \bl{three} simultaneously vocalizing sperm whales. Results of our proposed method are obtained by averaging over 100 Monte Carlo runs. Since no $z$-position estimates are provided in \cite{Nosal2013}, they are not shown.}
    \label{fig:dataResultsMulti}
    \vspace{-4mm}
\end{figure}

\begin{figure}
    \centering
    \includegraphics[scale=0.45]{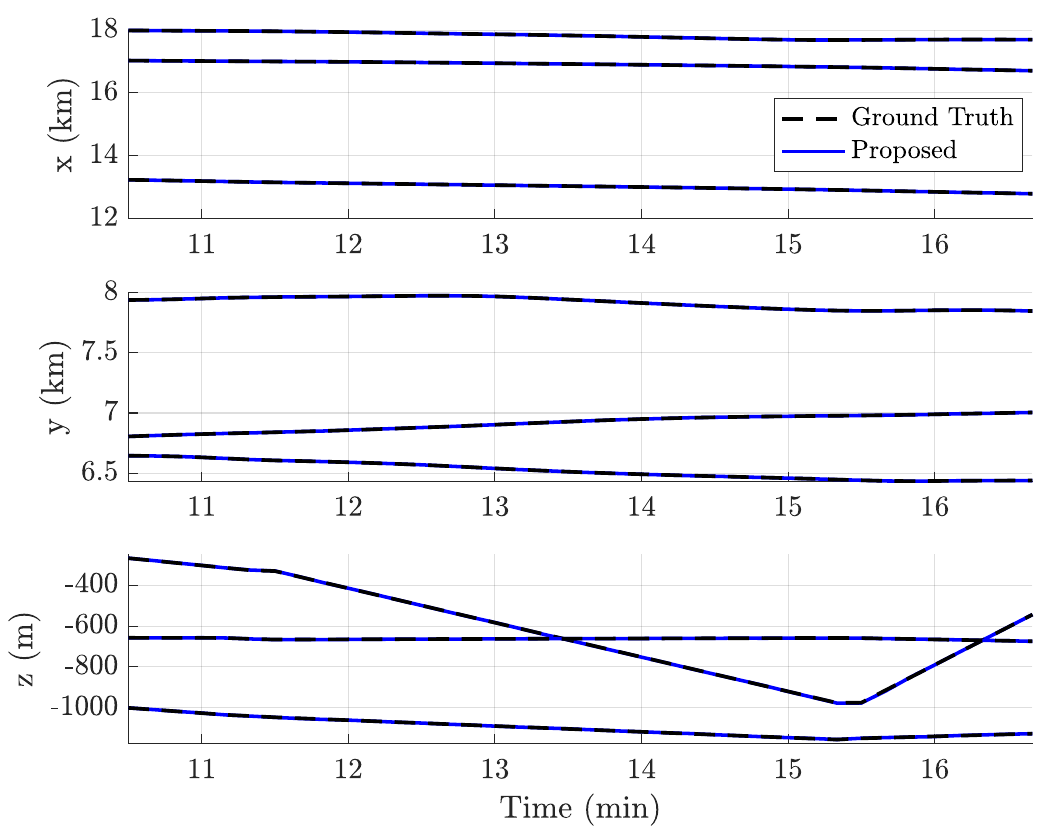}
    \vspace{-4mm}
    \caption{3-D tracking results of our proposed method for the simulated scenario of \bl{three} simultaneously vocalizing sperm whales. Results of our proposed method are obtained by averaging over 100 Monte Carlo runs.}
    \label{fig:simResultsMulti}
    \vspace{-3mm}
\end{figure}

Results of 3-D tracking for the multiple whale dataset are shown in Fig. \ref{fig:dataResultsMulti}, which compares our proposed method with other methods that use the same dataset \cite{Nosal2013,Gruden2025}.
The results in \cite{Nosal2013} only provide 2-D estimates, namely in $x$ and $y$, as they do not use the surface reflections needed to accurately estimate in $z$.
The $x$-position results show that our proposed method performs similarly to those in \cite{Nosal2013,Gruden2025}. 
Our proposed method's $y$-position results \bl{deviate slightly from those of \cite{Gruden2025} for the two} whales with lower $y$-position values. This behavior is most likely due to multiple detections in the measurements and the parameter setting of $\xi_{\mathrm{SR}}^{\bl{(s)}}=0.5$. With this parameter setting, our method is likely to associate measurements with pairs of paths involving surface reflections even if those arrivals are sparse in the data. A lower value of $\xi_{\mathrm{SR}}^{\bl{(s)}}$ can help mitigate this behavior, but the detection probability remains unchanged as it characterizes the sensing process rather than the quality of data.
While consistently agreeing with the results of \cite{Gruden2025} for \bl{two} of the whales, the $y$-position results of \cite{Nosal2013} notably agree more with our proposed method's results for the whale \bl{with the lowest $y$-position}.
Due to the sparsity of surface reflections, the method in \cite{Gruden2025} struggles to provide estimates of the depth trajectories for the whales, as seen by the method's limited results in the $z$-position.
Our method consistently provides depth trajectories; it is able to do so by relying on the motion model in \eqref{eq:stateTransition}, even with limited measurements due to sparse surface reflections. 
As such, the resulting trajectory of the whale beginning at position $z \approx -300$\bl{\,m} demonstrates movement of constant velocity towards the surface, whereas the method in \cite{Gruden2025} estimates a significant decrease to $z \approx -1$\bl{\,km} at about 15.3\,min. This abrupt change in $z$ is discussed in \cite{Gruden2025} as questionable, but the hypothetical dive is included in the ground truth of the simulated data in Fig. \ref{fig:simResultsMulti}. There are no ground truth tracks for the \bl{three} sperm whales of this dataset, but the results are consistent with typical sperm whale behavior. 

Working with real data proves to be difficult, as demonstrated with the multiple sperm whale dataset which has sparse surface reflections.
We analyze our proposed method's results from simulated data with more availability of surface reflections. Results of 3-D tracking for this simulated scenario of \bl{three} sperm whales are shown in Fig. \ref{fig:simResultsMulti}, based on averaging over 100 Monte Carlo runs. \rd{The resulting \bl{3-D \textit{root-mean-square error (RMSE)} is 6.6\,m}, which is computed by averaging over all Monte Carlo runs, time steps, and whales.} Availability of more arrivals, namely surface reflections, drastically improves performance compared to the results in Fig. \ref{fig:dataResultsMulti}.

\vspace{1mm}
\section{Conclusion} 

We presented a probabilistic framework for 3-D passive acoustic tracking of multiple vocalizing sperm whales with a wide-baseline hydrophone array. By integrating TDOA measurements from direct and surface-reflected arrivals within the framework of BP, our method directly addresses the nonlinearities and \bl{data association} uncertainties inherent in multipath propagation. The likelihood function incorporates the Bellhop ray-tracing engine through a precomputed grid of modeled arrivals with fast interpolation, enabling realistic modeling of direct and surface-reflected paths based on sound speed profiles and thereby exploiting all available acoustic information. Results on real AUTEC data of both a single whale and multiple whales demonstrate tracking performance comparable to existing approaches while handling the nonlinearity of the received measurements. Results on simulated multiple whale data demonstrate the full capability of the proposed method when sufficient surface reflections are available.  
Future work will extend the proposed method to an unknown number of \bl{simultaneously} vocalizing animals, which would allow analysis of the full \bl{dataset} used in this work.

\vspace{1mm}
\section*{Acknowledgment}
This work was supported in part by the Office of Naval Research under Grant Nos. N00014-23-1\bl{-}2284, N00014-24-1\bl{-}2021, and N00014-22-1-2772. Data were provided by the Naval Undersea Warfare Center; special thanks to D. Moretti, R. Morrissey, and N. DiMarzio\vspace{0mm}.

\renewcommand{\baselinestretch}{0.98}\small\normalsize
\bibliographystyle{IEEEtran}
\bibliography{IEEEabrv,Books,Papers,Temp,references}

\end{document}